\documentclass[aip,graphicx,twocolumn,reprint]{revtex4-1}
\usepackage{graphicx}
\usepackage{float}

\draft 
\begin{document}


\title{Temperature configurable light-emitting diode (LED) array as a reconstructive spectrometer} 



\author{Yong Xie}
\email[]{yxie@xidian.edu.cn}
\affiliation{Key Laboratory of Wide Band-Gap Semiconductor Technology \& Shaanxi Key Laboratory of High-Orbits-Electron Materials and Protection Technology for Aerospace \\
School of Advanced Materials and Nanotechnology, Xidian University, Xi’an 710071, China}
\affiliation{2D Foundry Research Group \\
Instituto de Ciencia de Materiales de Madrid (ICMM-CSIC) \\
Sor Juana In\'{e}s de la Cruz 3 \\
28049 Madrid, Spain}

\author{Thiago L. Vasconcelos}
\email[]{tlvasconcelos@inmetro.gov.br}
\affiliation{Materials Metrology Division, Instituto Nacional de Metrologia Qualidade e
Tecnologia (INMETRO), Duque de Caxias-RJ, 25250-020, Brazil}

\author{Nuria Jim\'{e}nez-Ar\'{e}valo}
\affiliation{2D Foundry Research Group \\
Instituto de Ciencia de Materiales de Madrid (ICMM-CSIC) \\
Sor Juana In\'{e}s de la Cruz 3 \\
28049 Madrid, Spain}

\author{Eduardo R. Hern\'{a}ndez}
\email[]{eduardo.hernandez@csic.es}
\affiliation{Computational Materials Laboratory \\
Instituto de Ciencia de Materiales de Madrid (ICMM-CSIC) \\
Sor Juana In\'{e}s de la Cruz 3 \\
28049 Madrid, Spain}

\author{Andres Castellanos-Gomez}
\email[]{andres.castellanos@csic.es}
\affiliation{2D Foundry Research Group \\
Instituto de Ciencia de Materiales de Madrid (ICMM-CSIC) \\
Sor Juana In\'{e}s de la Cruz 3 \\
28049 Madrid, Spain}


\date{\today}

\begin{abstract}
We present a low-cost approach to reconstructive spectrometry using arrays of commercial light-emitting diodes (LEDs). Unlike existing systems that require expensive custom-made components, our method operates LEDs in photovoltaic mode to reconstruct spectral information. A key aspect is the use of temperature as a tuning parameter to boost reconstruction accuracy. This proof-of-concept enables the development of accessible spectrometers for portable field applications, which could be particularly relevant in agriculture and the food industry.
\end{abstract}


\maketitle 

The development of low-cost, portable spectroscopic tools is crucial for democratizing access to spectral analysis technologies beyond specialized laboratories. Spectroscopic measurements, particularly in the visible and near-infrared (VIS-NIR) range, enable precise assessment of material properties and are extensively employed in agriculture, environmental monitoring, and food quality control\cite{Steeneken23}. In the agricultural sector, for example, multispectral sensors are increasingly used to monitor plant health, optimize irrigation, guide fertilization, and determine the optimal harvest time for fruits and vegetables by tracking subtle spectral changes associated with physiological processes such as chlorophyll degradation or sugar accumulation during ripening \cite{Mishra2017}. Several recent studies have proposed affordable multispectral devices tailored for field applications. Fernández-Alonso et al.~\cite{agriculture13081467} developed a portable 7-band spectrophotometer that enables real-time assessment of crop status through vegetation indices at a cost below USD 100.  Similarly, Botero-Valencia {\em et al\/}.~\cite{instruments8010024} reported a dual-detector portable multispectral tool capable of simultaneous reflection and transmission measurements, coupled with a lightweight machine-learning model deployed on an embedded microcontroller. These contributions represent significant steps toward bringing spectral analysis into low-resource environments, enabling practical applications such as precision agriculture, fruit quality assessment, and hydric stress detection in plants.

Despite these advances, most portable multispectral devices are constrained by the limited number of their spectral bands. Typically, such appliances measure reflectance at a few fixed wavelengths and use this data to calculate specific vegetation indices, but they do not capture continuous spectral information. In contrast, reconstructive spectrometers~\cite{Redding2013,Yuan23} are designed to retrieve the full incident spectrum from a limited set of sensor responses. This is usually achieved by combining photodetectors with overlapping and complementary spectral responsivity curves and applying numerical inversion or neural network-based reconstruction models. The challenge, however, is to generate sufficiently diverse sensor responses across the spectrum while keeping the system compact and cost-effective. The state-of-the-art in reconstructive spectrometry has largely focused on miniaturization, with considerable efforts dedicated to developing micro- and nanoscale devices. Various strategies have been employed, including patterned filters/meta-surfaces integrated with commercial charge-coupled devices (CCDs)~\cite{You2024,Tang2024} and voltage-controlled photoresponse using atomically thin semiconductor heterostructures~\cite{Yoon2022,Quereda2022, Uddin2024, Darweesh2024,Zhang2024}. 
Although these approaches promise ultracompact form factors, they often require complex nanofabrication techniques and are not readily accessible or cost-effective for field-deployable systems. Therefore, there remains a need for solutions that extend the principles of reconstructive spectroscopy to low-cost, macroscopic platforms that can be easily implemented using commercially available components.

In this work, we demonstrate that light-emitting diode (LED) arrays operated in photodiode mode can serve as a versatile platform for reconstructive spectroscopy. LEDs, when reverse-biased or operated at low forward voltages, can function as photodetectors with spectral responsivity curves that are complementary to their emission spectra. By using an LED array covering a range of wavelengths and coupling the resulting photocurrent measurements to a neural network-based reconstruction model, we transform a simple multispectral setup into a functional reconstructive spectrometer, capable of retrieving spectral information with reasonable accuracy.
Beyond this basic implementation, we introduce a temperature-tunable strategy that leverages the temperature dependence of the semiconductor bandgaps in LEDs to further enhance spectral reconstruction capabilities. As temperature increases, the bandgap of semiconductor materials narrows, leading to a redshift in the spectral sensitivity of photodiodes -- a phenomenon described by Varshni's empirical law~\cite{Varshni1967}. By exploiting this intrinsic property, we introduce an additional "tuning knob" into our system: the responsivity curves of the LEDs can be systematically shifted by controlling the device temperature. This allows for the generation of additional, temperature-dependent sensing channels without modifying the hardware, effectively increasing the diversity of the sensor responses.

We first illustrate this concept using a commercially available LED array containing a relatively large number of different LEDs. This serves as a proof of concept, demonstrating how a multispectral sensor can be transformed into a reconstructive spectrometer through computational post-processing. We then address a more challenging scenario in which the number of available LEDs is drastically reduced. In this case, by using temperature modulation to shift the responsivity curves of each LED, we show that it is still possible to reconstruct the incident spectrum with high fidelity, even when operating with a significantly reduced set of spectral channels.

This temperature-configurable approach is inspired by recent developments in 2D materials, where our group demonstrated that strain engineering can be used to tune the photoresponse of ultrathin photodetectors for reconstructive spectroscopy applications~\cite{Vasconcelos2025}. Here, we extend the concept to macroscopic, commercially available LEDs, aiming at facilitating the development of robust, low-cost spectrometers that can be easily deployed in field scenarios. The method is particularly relevant for agricultural monitoring and quality control of fruits and vegetables, where affordable, adaptable spectral sensing tools could have a significant impact.

\begin{figure*}[tb]
    \centering
    \includegraphics[width=2\columnwidth]{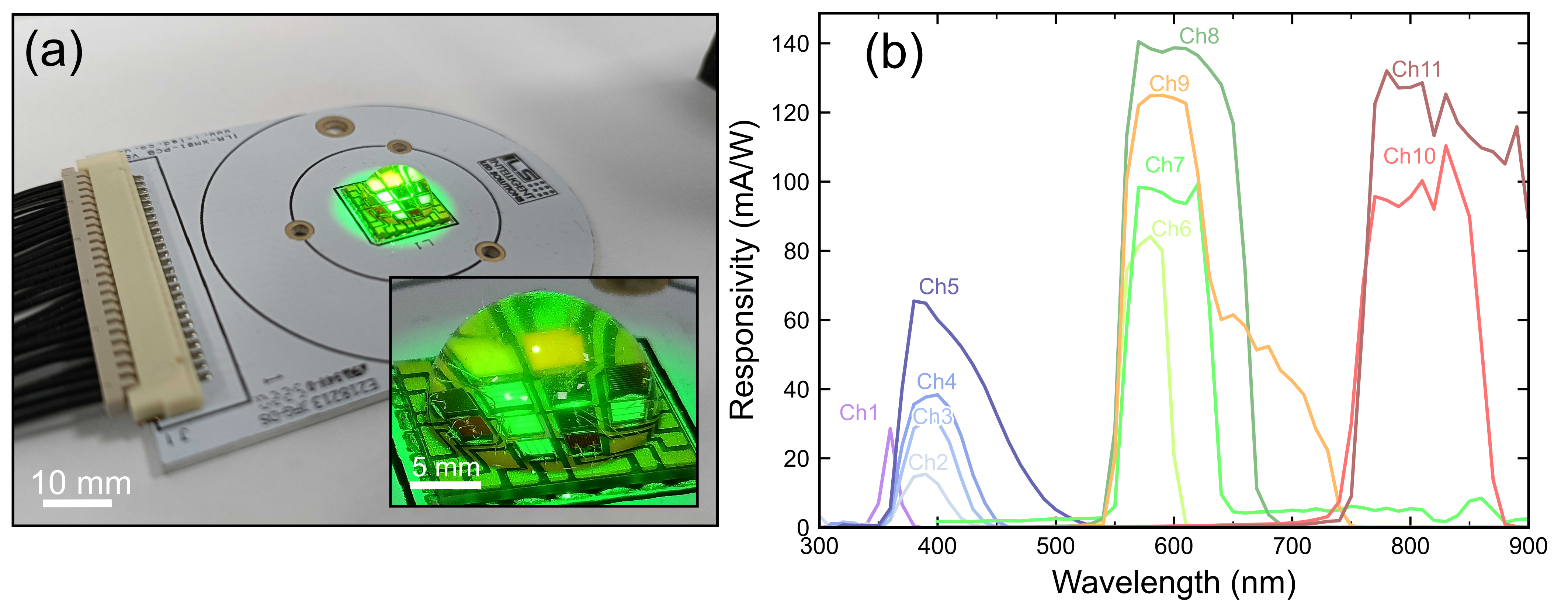}
    \caption{Overview of the experimental setup.
    \textbf{(a)} The LED-based photodetector system; the inset shows a magnified image of the light-sensing LED array.
    \textbf{(b)} Photoresponse curves of the 11 active different LEDs, showing their spectral characteristics.}
    \label{fig:experimental-setup}
\end{figure*}

\begin{figure}[tb]
    \centering
\includegraphics[width=\columnwidth]{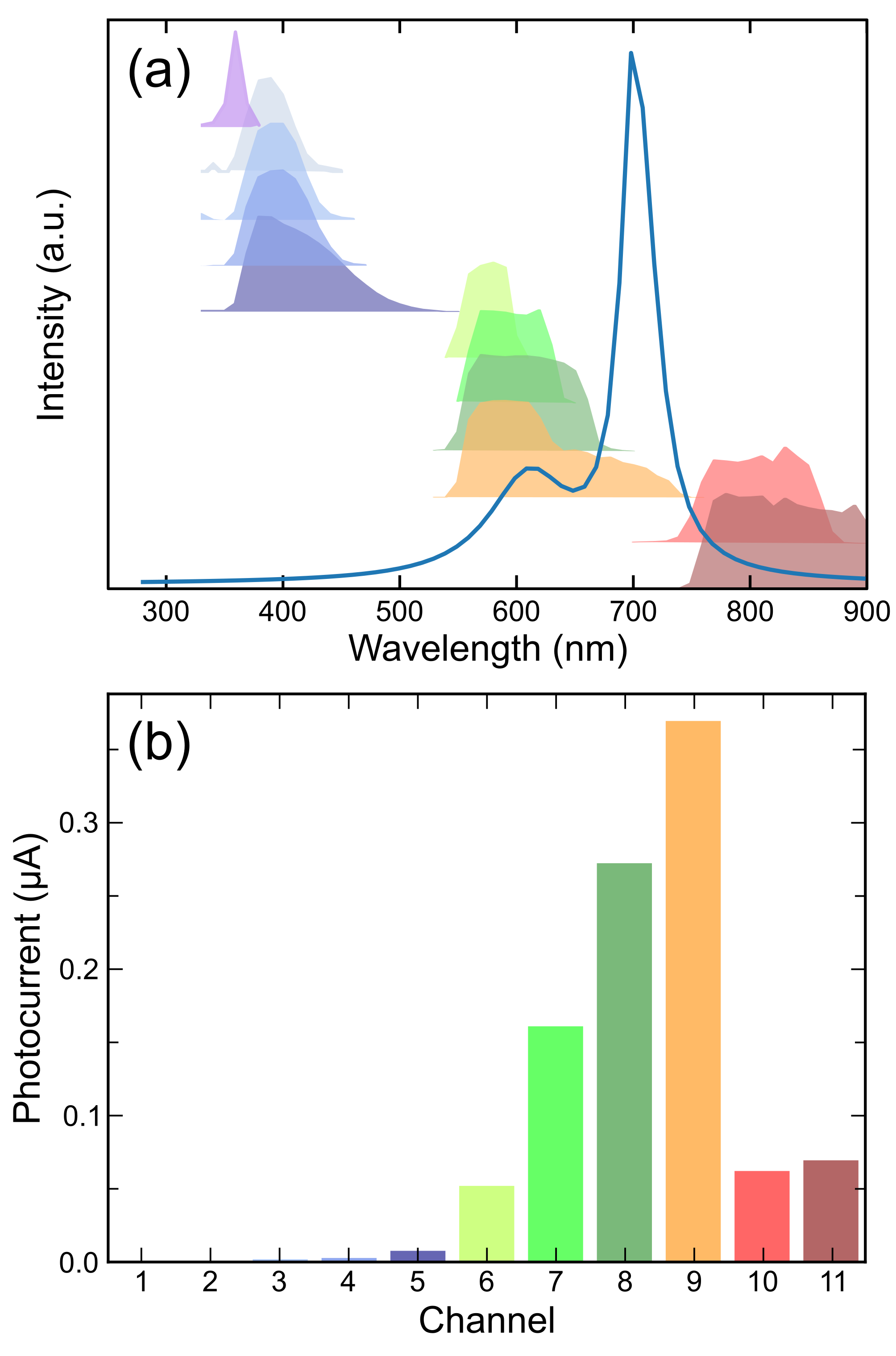}
    \caption{Training database construction. Panel (a) shows an example of a synthetic spectrum (indigo continuous line) superimposed on the measured sensor responsivity curves [Fig.~(\ref{fig:experimental-setup}b)]. Panel (b) displays the photocurrents that the synthetic spectrum shown in  panel (a) would produce, which are obtained from Eq.~(\ref{eq:signals}). The color coding of photocurrents in panel (b) corresponds to the channel responsivities shown in panel (a) and Fig.~(\ref{fig:experimental-setup}b).}
    \label{fig:synthetic-spectrum}
\end{figure}

\begin{figure}[tb]
    \centering
    \includegraphics[width=\columnwidth]{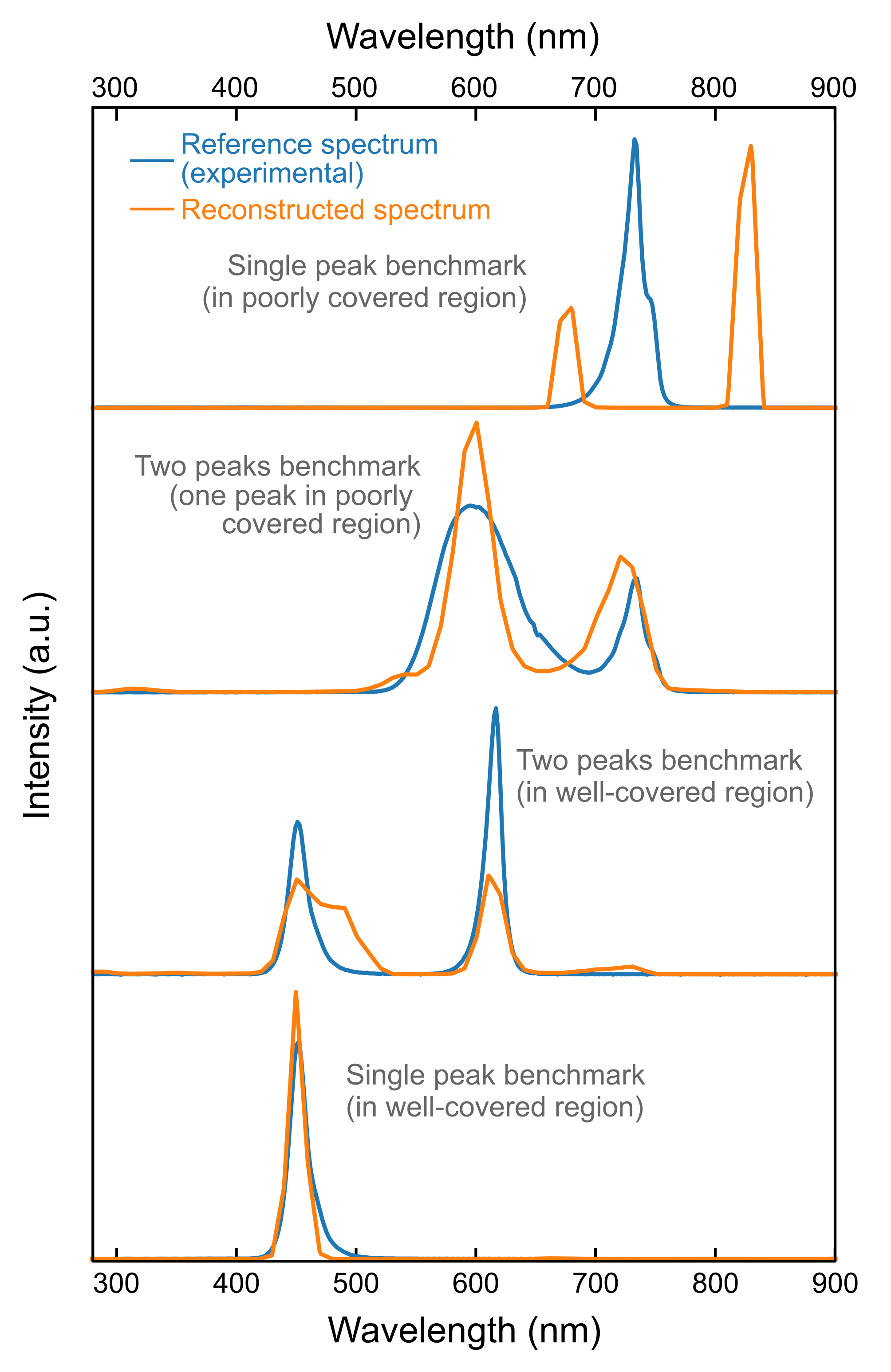}
    \caption{LED-based reconstructive spectrometer demonstration. Incident spectra are shown in blue, while reconstructed spectra, obtained from the experimentally measured photocurrents when the device is subject to the incident spectrum, are shown in orange. The first case (bottom) shows a single peak centred at 455~nm; next up, a double peak spectrum with peak positions at 595 and 740~nm; a double peak spectrum with peak positions at 455 and 617~nm; a single narrow peak spectrum at 740~nm; in this last case the quality of the reconstruction is impaired by the fact that the responsivity of the LED-based device is limited in the spectral range of the incident peak [see Fig.~(\ref{fig:experimental-setup})].}
    \label{fig:LEDReconstruction}
\end{figure}

The experimental setup for our first LED-based reconstructive spectrometer is illustrated in Fig.~(\ref{fig:experimental-setup}a). The device consists of an array of 12 LEDs of different colors. This commercial device was originally designed for multi-color illumination covering a spectral range from the near-infrared to the ultraviolet, but, as will be shown below, it can also function as a light sensor. In order to achieve this, we first calibrated the current generated by each LED under illumination by pulses of monochromatic light, with full width at half maximum (FWHM) approximately 10~nm, varying the pulse position from 280 to 900~nm in steps of 10~nm, while keeping each LED under an applied voltage of 0.2~V. The illumination source consisted of either a monochromatic light source (Bentham TLS120Xe) utilized specifically to calibrate the photoresponse, or a broadband white LED source (Thorlab, model number: MCWHF2) used for validation purposes. Light from the chosen source was directed onto the LED detection array via a UV-enhanced optical fiber (Thorlab, model number: M28L05 $\Phi = 400~\mu\text{m}$), ensuring uniform illumination. From 280 to 400~nm we used a UV-specific optical fiber, while from 400 to 900~nm a different one specifically designed for visible light was employed instead. Of the 12 LEDs, one channel had a peak emission in the infrared (925–955 nm) outside the experimental spectral range, and was therefore excluded from the reconstruction, leaving 11 effective photodetectors. Fig.~(\ref{fig:experimental-setup}b) shows the measured responsivity curves of the remaining LEDs. As can be seen, the responsivity curves of the 11 available channels cover the largest part of the spectrum between 350 and 900~nm, but individual channels are sensitive only within relatively narrow wavelength bands, meaning that at any particular wavelength a smaller number of channels is active. For example, at $\lambda = 400$~nm only four channels, namely 2, 3, 4, and 5, are active. There are also {\em blind spots\/} in the spectral range where no channel is active, such as from $\sim$500 to $\sim$540~nm, or $\sim$740~nm. In practical reconstructive spectrometers it is necessary to minimize (if possible eliminate) the appearance of blind spots, and to have, insofar as possible, complementary light sensitivity curves, so as to maximize the reliability and accuracy of the reconstruction process.

The role of the light sensors in our device is to encode the incident spectrum into a series of photocurrent intensities. The last remaining task, then, is to reconstruct the spectrum from those measured photocurrents. Mathematically, the spectral reconstruction  amounts to inverting the relation between measured signals and incident spectrum, given by
\begin{equation}
    I_i = \int_{\lambda_{min}}^{\lambda_{max}} D_i(\lambda) \cdot S(\lambda)\; d\lambda,
    \label{eq:signals}
\end{equation}
where $I_i$ is the measured response of detector {\em i\/}, $D_i(\lambda)$ is its spectral sensitivity or photoresponse, $[\lambda_{min}, \lambda_{max}]$ is the spectral range of interest and $S(\lambda)$ is the incident spectrum. A commonly used strategy to perform this inversion (see Yang {\em et al.}~\cite{Yang21}) involves representing $S(\lambda)$ as a linear combination of functions, e.g. equally spaced Gaussians spanning the spectral range. Then,
Eq.~(\ref{eq:signals}) transforms into a matrix relation:
\begin{equation}
\mathbf{I} = \mathbf{D} \cdot \mathbf{S},
\label{eq:matrix-inv}
\end{equation}
where the $\mathbf{D}$ matrix has a row per sensor and a column per each function in the linear expansion. The vector of coefficients $\mathbf{S}$ of the expansion can be obtained by matrix inversion. 

An alternative strategy, and the one we advocate in this work, consists of training a machine learning model to perform the reconstruction directly from the measured signals encoding the incident spectrum. In essence, a neural network is trained to learn the mapping between measured photocurrents and incident spectrum. It might appear that this would require the generation of a large database of experimentally measured photocurrents and corresponding incident spectra to train the model. However, this is not so: once the photoresponses $D_i(\lambda)$ have been characterized [see Fig.~(\ref{fig:experimental-setup}b)], it is possible to predict the photocurrents that any spectrum contained within the spectral range would produce, by directly evaluating the integrals in Eq.~(\ref{eq:signals}). The process is illustrated in Fig.~(\ref{fig:synthetic-spectrum}). It is therefore straightforward to generate a large database of fictitious yet plausible spectra, formed by the superposition of peaks with randomly chosen centers, widths and shapes (e.g. Gaussian, Lorentzian, etc.), and obtain the photocurrents that each spectrum would produce by evaluating Eq.~(\ref{eq:signals}). Constructing such a database can be done in a matter of seconds.

Fig.~(\ref{fig:LEDReconstruction}) illustrates the reconstruction capabilities of a multi-layer perceptron neural network model trained for this purpose. The model consisted of an input layer of size 11 neurons (the number of active channels), 2 hidden layers with 40 neurons each, and a final output layer of length 63, corresponding to the 63 wavelength values spanning a spectral range from 280 to 900~nm at intervals of 10~nm. We used the Softplus function as non-linear activation between each layer, with a final softmax function applied on the output so as to get a normalized spectrum. This model contains a total of 3103 learnable parameters, and is implemented in PyTorch~\cite{pytorch}. In order to train the model we generated a database of synthetic spectra with a number of peaks ranging between 1 and 3, of FWHM in the range 8 to 100~nm, and peak shapes randomly chosen each time between Gaussian, Lorentzian and Voigt shapes. Once generated, a spectrum was required to have intensities smaller than 3~\%\ of the maximum value at the edges of the spectral range. If this was not the case, the spectrum was rejected. Following this procedure, we generated a total of 50000 pairs of spectra and corresponding photocurrents, splitting them in ratios of 60\%\ for training and 20\%\ for validation and testing, respectively. The reconstructed spectra displayed in Fig.~(\ref{fig:LEDReconstruction}) were obtained from the trained model, providing as input the experimentally read-out photocurrents when the photodetector array was illuminated with the spectra shown in blue. As can be seen, the reconstruction strategy is capable of capturing the main features of the incident spectrum, with the exception of the case shown in panel (\ref{fig:LEDReconstruction}d), which corresponds to one of the blind spots identified in the photoresponse of the device [see Fig.~(\ref{fig:experimental-setup}b)]. In this particular case the incident spectrum consists of a superposition of at least two peaks (large intensity peak with a shoulder) centered at 740~nm. The reconstructed spectrum, in contrast, displays two separate peaks, roughly in the right area, but separated by a considerable distance in wavelength. It is possible to improve the quality of the reconstruction by increasing the number of hyperparameters in the reconstruction model (number of layers, and/or number of neurons per layer), but the important message here is that, in order to guarantee the quality of the reconstruction it is necessary to avoid the presence of blind spots/areas in the responsivity of the device, and to have responsivity curves that jointly span the whole spectral range of interest.

We now turn our attention to demonstrating the possibilities afforded by using temperature as a means to reconfigure reconstructive spectrometer devices. In this case, the detection unit comprised a zero-voltage LED array consisting of six individual LEDs (615~nm, 525~nm, 465~nm, white light, 590~nm, 400~nm), each one being selectively activated through an automated relay switching system. The switching between LEDs was managed sequentially by a dedicated relay module. Temperature stability of the LED array was ensured using a custom-built thermoelectric cooling (Peltier) element. Precise temperature control of this element was achieved by adjusting the applied voltage from programmable source meters (TENMA 72-2715). All hardware components, including the relay switching mechanism, Peltier temperature control, and optical illumination setup, were fully automated using custom Python scripts developed in-house. The programming logic employed in these scripts followed the approach previously outlined by Xie et al.~\cite{Xie2025}.

\begin{figure*}[t]
    \includegraphics[width=2\columnwidth]{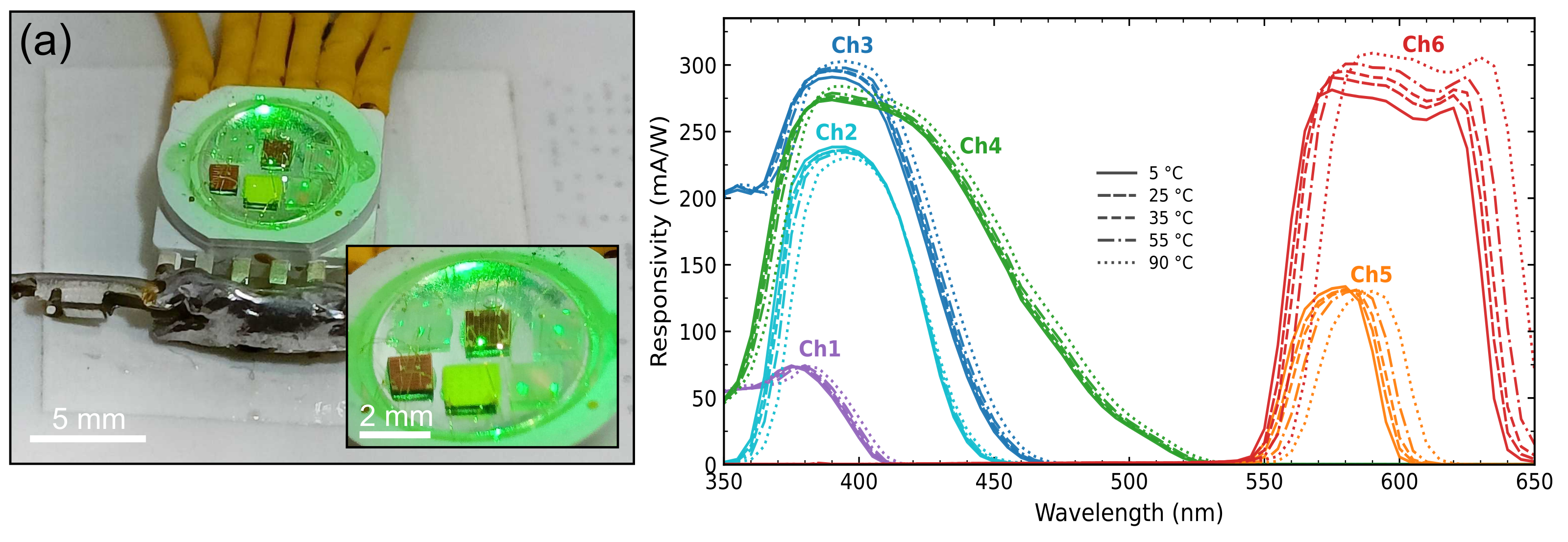}
    \caption{Temperature-configurable reconstructive spectrometer. Panel (a) displays a photographic image of the light-sensing device, with the inset showing a magnified view of the LED array, with the six different color LEDs clearly visible. Panel (b) shows the experimentally measured responsivity functions of the device. Each color curve labels a specific LED in the device at a specified temperature(see labels and inset).} 
    \label{fig:temperature-responsivity}
\end{figure*}

The photoresponses of the six LEDs at five different temperatures ($5^\circ\text{C}$, RT/$25^\circ\text{C}$, $35^\circ\text{C}$, $55^\circ\text{C}$, $90^\circ\text{C}$) are illustrated in Fig.~(\ref{fig:temperature-responsivity}).  As can be seen there, as the temperature is increased the photoresponses experience a red-shift, which is consistent with the band gap shrinking of semiconductors with increasing temperature~\cite{Varshni1967}. This red-shift is not homogeneous across LEDs and wavelength range, but is generally not larger than 10~nm over the temperature range considered here. Although this temperature-induced shift is not dramatic, the availability of additional responsivity data, and hence additional measured photocurrents, will prove valuable in the context of spectral reconstruction, as we will show below. 

Following the same steps as in the 11-LED reconstructive spectrometer described above, we designed and trained a multi-layer perceptron neural network model to perform the spectral reconstruction for our temperature-configurable spectrometer. The model consisted of an input layer of size 30 neurons, corresponding to the 6-LED$\times$5~temperature photocurrent values that our device generates, followed by 4 hidden layers with 61 neurons each, and a final output layer of length 61, corresponding to the 61 wavelength values of 5~nm resolution at which responsivity data was measured. We used the Softplus function as non-linear activation between each layer, with a final softmax function applied on the output so as to get a normalized spectrum. As before, this model is implemented using PyTorch~\cite{pytorch}. We trained the reconstructive model on a database of synthetic spectra (50000 in total, with 60\%\ for training, and 20\%\ each for validation and testing). Spectra were generated as above, but now confined to the spectral range at which temperature-dependent responsivities were available, namely from 350 to 650~nm [see Fig.~(\ref{fig:temperature-responsivity}b)]. 

\begin{figure*}[tb]
    \centering
    \includegraphics[width=2\columnwidth]{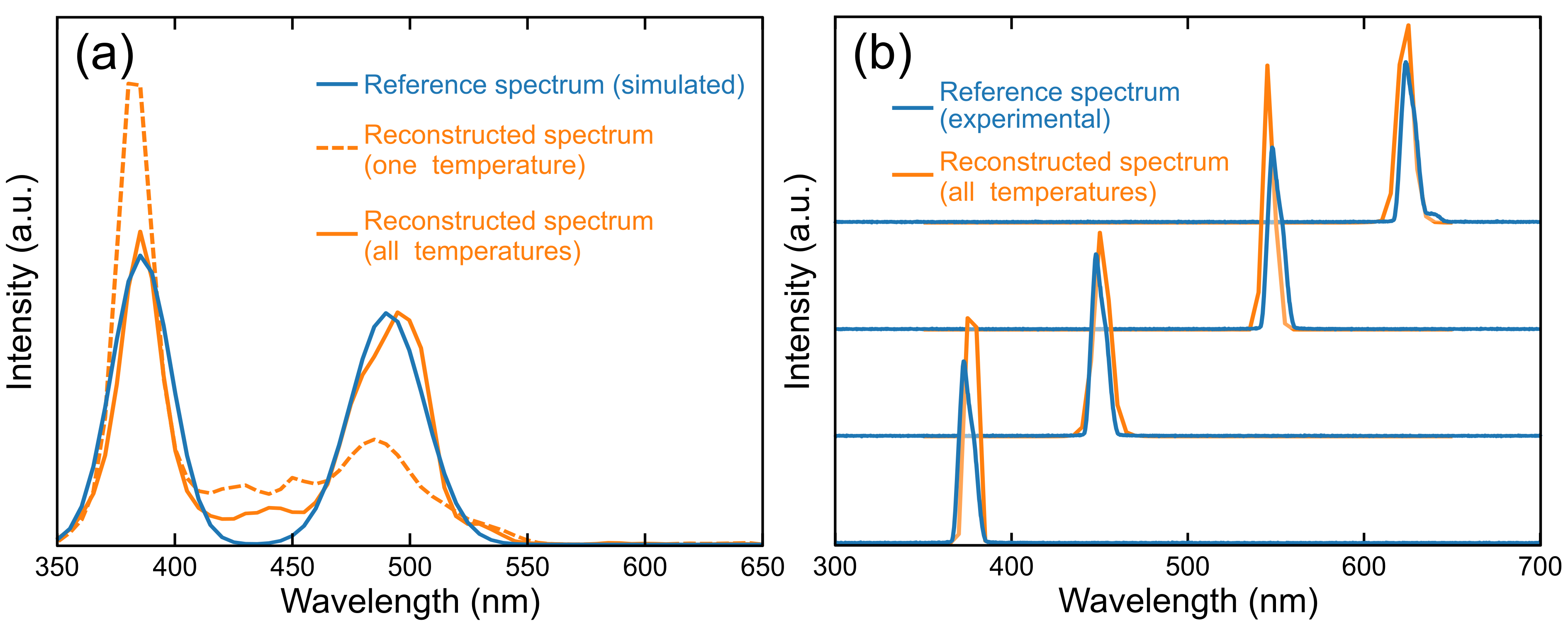}
    \caption{(a) Comparison of spectral reconstruction models with and without temperature-dependent photocurrents. The continuous blue line is the reference spectrum; the orange-dashed line is the reconstructed spectrum using only the six measured photocurrents at $5^\circ\text{C}$, while the continuous orange line is the spectrum resulting from using photocurrents obtained at all five temperatures (5, 25, 35, 55 and $90^\circ\text{C}$). (b) Temperature configurable reconstructive spectrometer demonstration. Blue curves are experimental peak positions centered at 375, 450, 550 and 625~nm, respectively. The orange lines are the reconstructed spectra obtained from our model (see text).}
    \label{fig:spectrum-reconstruction}
\end{figure*}

In Fig.~(\ref{fig:spectrum-reconstruction}a) we plot an example of the reconstruction capabilities of our model for a synthetic spectrum that was not used in the training of the model. In order to demonstrate the added-value of incorporating temperature-dependent response information in the reconstruction process, we compare the reconstructed spectrum obtained from two similar but different models: the first one uses the full set of 30 photocurrent values available at the different temperatures that the device operates at, whereas the second uses only the 6 photocurrent measurements at $5^\circ\text{C}$. As can be appreciated, while both models capture the general features of the target spectrum, it is clear that the reconstruction process that has access to temperature-dependent photocurrents performs a more accurate reconstruction.

In Fig.~(\ref{fig:spectrum-reconstruction}b) we illustrate the reconstruction of a series of experimental spectra in the form of narrow peaks spanning the spectral range 350-650~nm, as achieved by the temperature-configurable reconstructive spectrometer. The photocurrents used as input for each reconstruction were experimentally measured when the device was exposed to a monochromatic pulse of light (FWHM $\sim$10~nm) generated by a Bentham TLS120Xe light source, centered at the indicated wavelength. As can be seen, peak positions and shapes are satisfactorily reconstructed throughout the considered spectral range. 
In addition, we find that a reduced sensing configuration based on only three RGB-like LEDs, operated across the five available temperature set points, already yields reasonable reconstruction performance, as demonstrated in Supplementary Figs.~S4 and~S5.


To summarize, in this letter we have demonstrated how commercially cheap and readily available LED arrays can be used as the main component to manufacture reconstructive spectrometer devices. Furthermore, we have shown how it is possible to harness temperature as an additional degree of freedom in order to improve the reconstructive capabilities of such devices. The spectrometers reported here serve primarily as proof-of-concept; devices built on the same principles could also find applications in fields requiring ultra-low cost portable spectrometers like environmental monitoring, agriculture and food quality control among others.

\section*{SUPPLEMENTARY MATERIAL}

See the Supplementary Material for an expanded description of the automated
measurement platform, wiring architecture, acquisition sequence, forward model,
and an additional study on the feasibility of RGB-based sensing configurations.

\section*{Acknowledgements}
This work was funded by the Ministry of Science and Innovation (Spain) through the Projects TED2021-132267B-I00, PDC2023-145920-I00, PID2023-151946OB-I00, and PID2022-139776NB-C66 and the European Research Council through the ERC-2024-PoC StEnSo (Grant Agreement 101185235) and ERC-2024-SyG SKIN2DTRONICS (grant agreement 101167218). We would also like to acknowledge the {\em Severo Ochoa Centres of Excellence\/} program through Grant CEX2024-001445-S. Y.X. was partially supported by  the Open Fund of State Key Laboratory of Infrared Physics (Grant No.SITP-NLIST-ZD-2024-01). N.J.A. acknowledges grant JDC2023-052025-I funded by MICIU/AEI/10.13039/501100011033 and by FSE+.

\section*{Data Availability Statement}
The PyTorch reconstructive models and the training datasets can be easily recreated from our description, but are available from the authors upon reasonable request. 

\section*{Conflict of interests}
The authors have no conflicts to disclose.

\section*{Author contributions}
 Y.X., T.L.V., N.J.A., and A.C.G. have contributed in equal measure to the experimental work reported here, while E.R.H. and Y.X. were responsible for the reconstruction neural networks and the training data. The manuscript has been written jointly by E.R.H., Y.X., and A.C.G. with input from all authors. All authors reviewed and approved its final version. The project was supervised by A.C.G.

\bibliography{aipsamp} 

\end{document}